\documentclass[11pt,twoside,a4paper,cmspaper,final,collab]{cms-tdr}
\def\svnVersion{c1d0bb8-D}\def\svnDate{2026/11/26}\def\cmsCernNoTag{CERN-EP-2026-286}\def\cmsCernDate{\today}\def\cmsMessage{Submitted to Physical Review Letters}
\begin{document}\cmsNoteHeader{HIN-24-019}

\newcommand {\pp}    {\ensuremath{\Pp\Pp}\xspace}
\newcommand {\PbPb}  {{PbPb}\xspace}
\newcommand {\EEC} {\ensuremath{\mathrm{EEC}}\xspace}
\newcommand {\EECs} {\ensuremath{\mathrm{EECs}}\xspace}
\newcommand{\SSPair}{S\times S}
\newcommand{\SBPair}{S\times B}
\newcommand{\BBPair}{B\times B}
\newcommand{\SBPrimePair}{S\times B'}
\newcommand{\BBPrimePair}{B\times B'}
\newcommand {\ptz}    {\ensuremath{\pt^\PZ}\xspace}
\newcommand {\ptt}    {\ensuremath{\pt^\text{ch}}\xspace}
\newcommand {\hybrid} {\textsc{Hybrid}\xspace}
\newcommand {\jewel} {\textsc{Jewel}\xspace}
\newcommand {\pyquen} {\textsc{Pyquen}\xspace}

\ifthenelse{\boolean{cms@external}}
  {\newcommand{\paperfigwidth}{0.72\textwidth}}
  {\newcommand{\paperfigwidth}{0.9\linewidth}}

\cmsNoteHeader{HIN-24-019}

\title{Energy-energy correlators in \texorpdfstring{\PZ}{Z} boson tagged \texorpdfstring{\PbPb}{PbPb} and \texorpdfstring{\pp}{pp} collisions at \texorpdfstring{5.02\TeV}{5.02 TeV}}

\date{\today}

\abstract{
The first measurement of an energy-energy correlator (\EEC) in lead-lead (\PbPb) collision events containing an identified \PZ boson is presented. The data were collected by the CMS detector in 2018 at a nucleon-nucleon center-of-mass energy of 5.02\TeV and correspond to an integrated luminosity of 1.67\nbinv. The \EEC, which is predicted to be sensitive to modifications of parton showers and medium recoil in a quark-gluon plasma, is determined by summing the products of transverse momenta for all particle pairs in events containing a \PZ boson. The results are presented as functions of the angular separation between pairs of particles and of the \PbPb collision overlap geometry. A similar analysis is also presented for proton-proton (\pp) collision data, recorded in 2017, with an integrated luminosity of 301\pbinv at the same center-of-mass energy. Significant modification of the \EEC is observed in central \PbPb collisions as compared to the \pp reference data. The effect disappears in \PbPb collisions with smaller overlaps.
}

\hypersetup{%
pdfauthor={CMS Collaboration},%
pdftitle={Energy-energy correlators in Z boson tagged PbPb and pp collisions at 5.02 TeV},%
pdfsubject={CMS},%
pdfkeywords={CMS, physics, energy-energy correlator, Z, heavy ion}}

\maketitle

The quark-gluon plasma (QGP), a state of matter in which quarks and gluons are deconfined, can be studied in high-energy heavy ion collisions~\cite{Busza:2018rrf}, 
as has been done at the BNL RHIC~\cite{STAR:2005gfr,PHENIX:2004vcz,PHOBOS:2004zne,BRAHMS:2004adc} and the CERN LHC~\cite{ALICE:2022wpn,CMS:2024krd}.
In these collisions, parton scatterings with high momentum transfer occur much earlier than the formation of the QGP and, 
consequently, these partons can act as tomographic probes of the plasma~\cite{PhysRevD.27.140}. 
As they traverse the QGP, the partons interact strongly with the medium and lose energy, leading to the phenomenon known as ``jet quenching."
Evidence for jet quenching has been provided by experimental measurements 
of fragments produced by high-momentum partons, including 
jets~\cite{Chatrchyan:2011sx, Aad:2010bu, ATLAS:2014cpa, Adam:2015doa, Khachatryan:2016jfl, Adam:2015ewa, Adamczyk:2016fqm} 
and high transverse momentum (\pt) hadrons~\cite{Adams:2003kv, Adare:2008qa, Abelev:2012hxa, Aad:2015wga, CMS:2012aa, Khachatryan:2016odn}. 

The mechanisms behind jet quenching are not understood in complete detail, and a number of processes likely contribute.
Perturbative quantum chromodynamics (pQCD)-based models, such as \jewel~\cite{Zapp:2008gi,Zapp:2012ak,Zapp:2013vla}, describe parton energy loss through collisions with medium constituents and medium-induced radiation. Alternative approaches, for example the \hybrid model~\cite{Casalderrey-Solana:2014bpa}, combine a pQCD parton shower with an energy-loss prescription motivated by anti-de Sitter/conformal field theory correspondence (AdS/CFT)~\cite{Maldacena:1997re}. In both approaches, energy and momentum transferred from a hard-scattered parton can be carried by recoiling medium constituents and the collective response of the QGP, contributing to the production of low-\pt particles~\cite{Apolinario:2022vzg,Cao:2022odi}. The angular distribution of these particles can probe how energy is redistributed. Measurements of \PZ boson--hadron and dijet--hadron correlations by the CMS Collaboration have provided evidence of a QGP medium response to high-\pt partons, including the observation of a jet-induced diffusion wake~\cite{CMS:2025dua,CMS:2026mur}.

Energy-energy correlators (\EECs) have recently emerged as powerful tools for investigating QCD phenomena.
The \EECs quantify angular correlations between particle pairs in an event, weighted by the product of either their energies or their transverse momenta.
Their dependence on pair angular separation provides insight into the underlying physics processes~\cite{Hofman:2008ar}.
Calculations of \EECs in proton-proton (\pp) and electron-positron collisions provide baselines for heavy ion studies and are under good theoretical control~\cite{MoultZhu:2025EECReview}.
Theoretical studies show that \EEC observables can be used to probe the evolution time scales of the medium and the angular structure of medium response~\cite{Andres:2022ovj,Andres:2023ymw,Yang:2023dwc,Barata:2023zqg,Bossi:2024qho}.
Comparing \EECs from central lead-lead (\PbPb) collisions with those from \pp data shows how momentum-weighted particle-pair correlations change in the presence of a QGP.
Repeating this comparison with different charged-particle \pt thresholds helps probe contributions from lower-\pt particles associated with energy deposited in the medium~\cite{Barata:2023bhh,Andres:2024ksi}.
Comparisons with models of shower modification and parton energy loss in a QGP, including variants that treat the response of the medium differently, can offer insight into the physics mechanisms that affect the \EECs.

The CMS Collaboration reported the first measurement of an \EEC in heavy ion collisions~\cite{CMS:2025ydi}. The analysis used particle pairs within cones around inclusive high-\pt jets. 
Related measurements have also been performed in smaller collision systems by the STAR and ALICE Collaborations~\cite{STAR:2025EEC,ALICE:2026EECpPb}.
However, selecting high-\pt jets creates a bias towards a relatively unquenched sample. 
Also, analyzing \EECs based only on particles inside a jet cone restricts the accessible angular separations according to the jet radius. Previous measurements of \PZ boson--jet and \PZ boson--hadron correlations have used the boson momentum to study medium-induced modifications of the recoiling hadronic system~\cite{CMS:2017eqd,CMS:2021otx,ATLAS:2020wmg}.
In this Letter, we present the first measurement of an \EEC calculated using all charged-particle tracks 
in events with a reconstructed \PZ boson, hereafter referred to as \PZ-tagged events. The decay products of the \PZ boson are excluded from the \EEC, and no explicit jet reconstruction is performed. 
The specific influence of the \PZ boson on the \EEC is then determined by subtracting an underlying event background distribution found by 
analyzing minimum bias (MB) events in data, where the event selection does not require the presence of a hard process. 

The \EEC used here is defined by
\begin{equation}
    \EEC(\Delta R) = \frac{1}{N_{\PZ}} \sum_{\text{event}} \Bigl[\sum_{i < j} \,\,\pt^i \pt^j \,\delta(\Delta R - \Delta R_{ij})\Bigr],
	\label{eec}
\end{equation}
where indices $i$ and $j$ loop over all charged particles in a given event, 
$\Delta R_{ij}=\sqrt{\smash[b]{(\Delta\eta_{ij})^2+(\Delta\phi_{ij})^2}}$ is the angular separation of the pair $i$ and $j$ defined by their 
pseudorapidity difference $\Delta \eta_{ij}=\eta_i-\eta_j$ and azimuthal difference $\Delta \phi_{ij}=\phi_i-\phi_j$, 
and $N_{\PZ}$ is the number of \PZ boson tagged events. 
The delta function $\delta(\Delta R - \Delta R_{ij})$ selects charged-particle pairs according to their angular separation $\Delta R_{ij}$, so that their contributions enter the corresponding angular separation ($\Delta R$) ranges in the measured distribution.
The data are extracted as a function of $\Delta R$ in variable-width intervals over $0.02 < \Delta R < 4$. 
Charged-particle tracks that are matched to muons from the \PZ boson decay are excluded from consideration. 
This analysis extends the measurement of \EECs, previously restricted to the angular extent of high-\pt jets~\cite{CMS:2025ydi}, 
up to $\Delta R = 4$, and explores the influence of the medium response to lower-energy particles.

The \PbPb collision data were collected with the CMS detector at the LHC, at a nucleon-nucleon center-of-mass energy of $\sqrtsNN = 5.02\TeV$. 
They correspond to an integrated luminosity of $1.67\nbinv$~\cite{CMS:LUM-20-002}. 
The \PZ boson is identified in the dimuon decay channel.  Particle tracks are used for the derivation of the \EEC, 
leveraging the excellent resolution of the CMS tracker.
In addition, \pp collision data at the same center-of-mass energy, recorded in 2017 with an integrated luminosity of 301\pbinv~\cite{CMS:LUM-19-001}, 
are analyzed to establish a reference where an extended QGP medium is absent. Tabulated results are provided in the HEPData record for this analysis~\cite{HEPData}.
The results are compared with theoretical models of parton energy loss, including variants that account for medium response or recoil.

The central feature of the CMS detector~\cite{Chatrchyan:2008zzk,CMS:2023gfb} is a superconducting solenoid of 6\unit{m} internal diameter, 
providing a magnetic field of 3.8\unit{T}. 
Within the solenoid volume are a silicon pixel and strip tracker, a lead tungstate crystal electromagnetic calorimeter (ECAL), 
and a brass and scintillator hadron calorimeter. 
Hadron forward (HF) calorimeters extend the pseudorapidity coverage up to $\abs{\eta}=5.2$. 
For \PbPb events, the HF signals are used to determine the degree of overlap (``centrality'') of the two colliding nuclei~\cite{Chatrchyan:2011sx}. 
Muons are measured in the pseudorapidity range $\abs{\eta} < 2.4$, with detection planes made using three technologies: drift tubes, cathode strip chambers, and resistive-plate chambers. 
The single-muon trigger efficiency exceeds 90\% over the full $\eta$ range, and the efficiency to reconstruct and identify muons is greater than 96\%~\cite{CMS:2018rym}.

The \PZ boson event samples are selected online using a dedicated lepton trigger,
requiring one muon with $\pt > 12\GeV$ and $\abs{\eta}< 2.4$~\cite{Khachatryan:2016bia}.
Processes involving virtual photons within the same dimuon mass range (60--120\GeV) are considered part of the signal.
In the offline analysis, noncollision events are excluded following the procedure described in Ref.~\cite{Khachatryan:2016odn}.
The average pileup, defined as the mean number of collisions per bunch crossing, is 2 in \pp collisions and less than 0.01 in \PbPb collisions.
Centrality, representing the fraction of the total inelastic hadronic cross section, 
is determined based on the percentiles of the total energy deposited in the HF calorimeters, 
with 0\% indicating the most central (\ie, head-on) collisions~\cite{Chatrchyan:2011sx}.
The results for \PbPb collisions are presented in three centrality intervals: 0--30\%, 30--50\%, and 50--90\%.

The \MGvATNLO v2.4.2~\cite{Alwall:2014hca} next-to-leading order (NLO) Monte Carlo (MC) event generator (interfaced with \PYTHIA~8.212~\cite{Sjostrand:2014zea}, 
tuned with the underlying event tune CP5~\cite{CMS:2019csb}), is used to simulate $\PZ+\text{jet}$ signal events. 
In the case of \PbPb collisions, embedded samples are created by overlapping \MGvATNLO signal events with MB heavy ion events 
modeled using the {\HYDJET}~1.9 MC event generator~\cite{Lokhtin:2005px}. 
The generated events are then propagated through the model of the CMS apparatus based on \GEANTfour~\cite{geant4}. 
These MC samples are employed to evaluate reconstruction and selection efficiency, calibrations, and to study the background.

Muon candidates are selected by requiring reconstructed track segments in at least two muon detector planes and a good-quality fit when connecting them to tracker tracks~\cite{CMS:2018rym}.
Muons must have $\pt > 20\GeV$ and $\abs{\eta} < 2.4$. 
The charged-hadron track reconstruction used in both \pp and \PbPb collisions is described in Ref.~\cite{Chatrchyan:2014fea}.
Corrections for the reconstruction inefficiency for muons and for charged-hadron tracks, and also for the misreconstruction rate of hadron tracks, are obtained following the procedure outlined in Ref.~\cite{Khachatryan:2016odn},
which uses identical selection criteria.  

The \PZ boson candidates are formed by taking pairs of oppositely charged muons,
 with reconstructed invariant mass between 60 and 120~\GeV, and a \PZ candidate transverse momentum \ptz within $40<\ptz<200\GeV$. 
Corrections are applied to account for losses due to reconstruction efficiency, 
muon identification, and trigger selections~\cite{CMS:2018rym}.
The resulting kinematics for reconstructed \PZ bosons are well described by the MC simulations~\cite{CMS:2021kvd}.
To calculate the \EEC, each track is correlated with all tracks in the same event that pass a charged-particle \pt threshold $\ptt > 2\GeV$ 
and have $\abs{\eta^\text{ch}} < 2.4$, after excluding the tracks that are matched to muons from the \PZ boson decay.

The long-range angular structure of the hadronic system recoiling from the \PZ boson is studied using the \EEC defined in Eq.~(\ref{eec}).
We employ an event mixing method to isolate the contribution associated with the \PZ boson and remove the background from underlying events resulting 
from  other binary nucleon-nucleon collisions present in the heavy ion collision, 
which are dominated by soft scatterings. 
In any given \PbPb event containing a \PZ boson, the ``signal'' ($S$) refers to the \EEC part associated with the \PZ boson, 
while the ``background'' ($B$) refers to the unassociated part.
Using Eq.~(\ref{eec}), the measured correlation, $\EEC_{\PZ}(\Delta R)$, involves a combination of both $S$ and $B$ contributions: 
($\SSPair$), ($\SBPair$), and ($\BBPair$), where ($\SSPair$) is the correlation of interest, 
($\SBPair$) is the correlation between the signal contribution and background contribution, 
and ($\BBPair$) is the correlation based solely on background contribution.
The ($\BBPair$) contribution is estimated by calculating the \EEC using charged-particle pairs 
from an MB event ($\EEC_\text{MB}$) without a \PZ boson.
The ($\SBPair$) contribution is more complex and is obtained by mixing a \PbPb event containing a \PZ boson 
with an MB event ($\EEC_{\PZ\text{+MB}}$). 
However, this results in a mixture of ($\SBPrimePair$) and ($\BBPrimePair$), 
where $B'$ denotes a background contribution different from the one present in the \PZ boson event. 
Since an ensemble average is taken over all events, the ($\SBPrimePair$) 
contribution in the mixed event sample is the same as the ($\SBPair$) contribution for the \PZ boson events.
The second term,  ($\BBPrimePair$), can be estimated by correlating tracks from different MB events ($\EEC_\text{MB+MB'}$).  
Then, the ($\SBPair$) contribution can be obtained by the difference $\EEC_{\PZ\text{+MB}}(\Delta R) - \EEC_\text{MB+MB'}(\Delta R)$.
Finally, the \EEC of interest is given by
\ifthenelse{\boolean{cms@external}}
{\begin{multline}
	\EEC\text{($\Delta R$)} = \EEC_{\PZ}(\Delta R) - (\EEC_{\PZ\text{+MB}}(\Delta R) \\- \EEC_{\text{MB+MB'}}(\Delta R)) - \EEC_{\text{MB}}(\Delta R).
\end{multline}
}
{\begin{equation}
	\EEC\text{($\Delta R$)} = \EEC_{\PZ}(\Delta R) - (\EEC_{\PZ\text{+MB}}(\Delta R) - \EEC_{\text{MB+MB'}}(\Delta R)) - \EEC_{\text{MB}}(\Delta R).
\end{equation}
}
The subtraction procedure is similar to those used in previous measurements~\cite{CMS:2025ydi,ATLAS:2026mns}. The MB events used in the mixing process are selected to match the total activity of the \PZ boson event, 
based on the total energy detected in the HF calorimeters. 
Their total event activity is adjusted to account for the extra event activity associated with the hard process containing the \PZ boson, 
following the same methodology as in Ref.~\cite{CMS:2021otx}.

Several sources of systematic uncertainties are considered, 
related to the efficiency corrections for reconstruction of tracks and muons and for muon identification, 
to the background subtraction procedure, to the modeling of pileup in \pp collisions, and to the centrality definition in \PbPb collisions.
The \EEC systematic uncertainty associated with each source is taken as the difference between the nominal \EEC value and
the result obtained when varying that source by its estimated uncertainty.

The uncertainty associated with the tracking efficiency is determined by comparing the track reconstruction 
efficiency between data and simulation~\cite{Khachatryan:2016odn}. 
Variations in muon efficiencies are based on the uncertainty in their data-to-MC differences, 
which are obtained using the ``tag-and-probe'' method~\cite{CMS:2011aa}.
The uncertainty associated with the background subtraction procedure is determined by changing the matching criteria 
in the event-mixing procedure and examining the effect on the measured \EEC.
The systematic uncertainty associated with the modeling of pileup in \pp collisions is estimated as the variation of results 
in simulation when restricting to events with only one interaction vertex.
The HF energy scale is varied to assess its effect on the determination of centrality intervals~\cite{CMS:2021kvd}.
The \EEC uncertainties associated with each source are then summed in quadrature to obtain the total systematic uncertainty.
For \PbPb collisions, the dominant uncertainties are those associated with the background subtraction procedure and the centrality definition.
For \pp collisions, the dominant uncertainties are those associated with the tracking efficiency at smaller $\Delta R$, and pileup at larger angles.

\begin{figure*}[!htbp]
    \centering
    \includegraphics[width=\paperfigwidth]{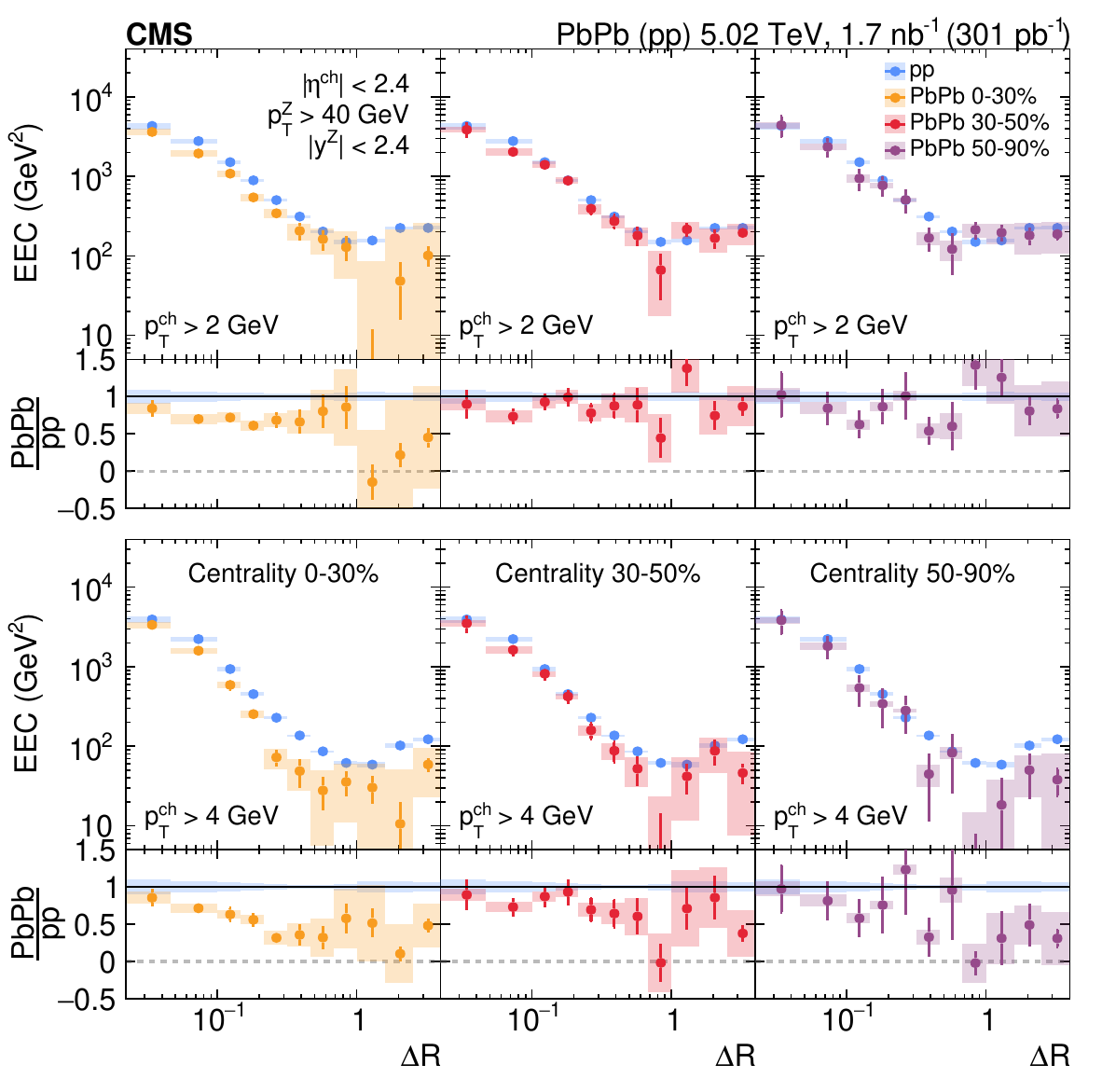}
    \caption{
	    Measured \EEC values for \pp (blue) and \PbPb collisions in the 0--30\% (orange), 30--50\% (red), and 50--90\% (purple) centrality intervals.  
	The results are shown for two \pt ranges: $\ptt > 2\GeV$ (top row) and $\ptt > 4\GeV$ (bottom row).
    The statistical uncertainties are shown as error bars, while the total systematic uncertainties, which are partially correlated across $\Delta R$ bins, are shown as shaded areas. 
	The lower panels show the ratio of the \EEC values in \PbPb collisions to the central value for \pp collisions, 
	with the uncertainties for the latter shown separately as the blue shaded areas around unity.
		}
    \label{fig:NominalResultLog}
\end{figure*}

The fully corrected \PZ boson tagged $\EEC(\Delta R)$ distributions in \pp and \PbPb collisions are shown in Fig.~\ref{fig:NominalResultLog} for two \ptt ranges and for the 0--30\%, 30--50\%, and 50--90\% centrality intervals.
A peak structure is observed at small $\Delta R$ values, which can be attributed to angular correlations among particles in the hadronic system recoiling from the \PZ boson.
For large values of $\Delta R$, the observable probes a nearly back-to-back configuration of particle pairs, and the \EEC values become very small.
This can be understood because the  \PZ boson, which is not included in the calculation of the \EEC, 
does not carry a color charge and largely decouples from the remainder of the system.

The two \ptt ranges, with $\ptt > 2\GeV$ and $\ptt > 4\GeV$, respectively, probe differentially the QGP medium response to the energy loss of traversing high-\pt particles. In the jet-quenching process, high-energy partons deposit energy into the QGP medium and produce medium-induced radiation and medium response, 
leading to particles with lower energy and therefore reducing the magnitude of the \EEC.
The particles affected by the medium response are expected to be found at lower energies, thus leading to differences in the \EEC values for the two \ptt ranges.

In the most peripheral (50--90\%) centrality interval, the results are consistent with the \pp result, albeit with large statistical uncertainty.
In the 0--30\% centrality interval, 
a smaller integral of the \EEC distribution is observed for \PbPb collisions compared to the \pp collision reference. 
This can be interpreted as an effect of jet quenching.
Also, for these events, the \PbPb/\pp ratio of \EEC values in the range  $0.1 < \Delta R < 1$ is larger 
for $\ptt > 2\GeV$ than for $\ptt > 4\GeV$, indicating less relative suppression with the lower charged-particle $\pt$ threshold.
This can be interpreted as the effect of including, with a lower \ptt threshold, more particles originating from the medium response. 
The difference between the results for the two \ptt thresholds identifies the angular scale where medium effects are significant, 
with these effects extending to large $\Delta R$ values.
The measurements do not suffer from jet selection bias and provide valuable new inputs for jet-quenching models.

\begin{figure*}[!htbp]
    \centering
    \includegraphics[width=\paperfigwidth]{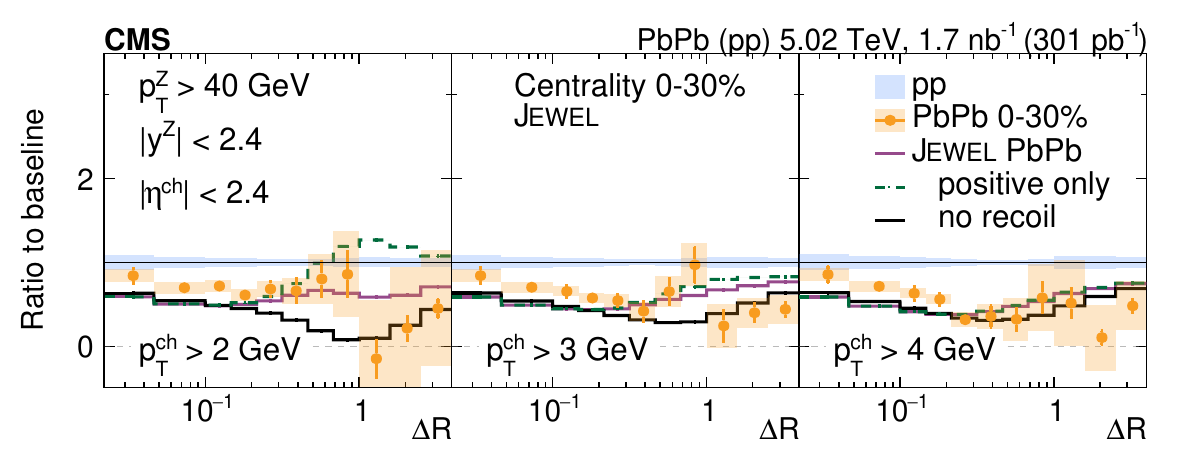}
    \includegraphics[width=\paperfigwidth]{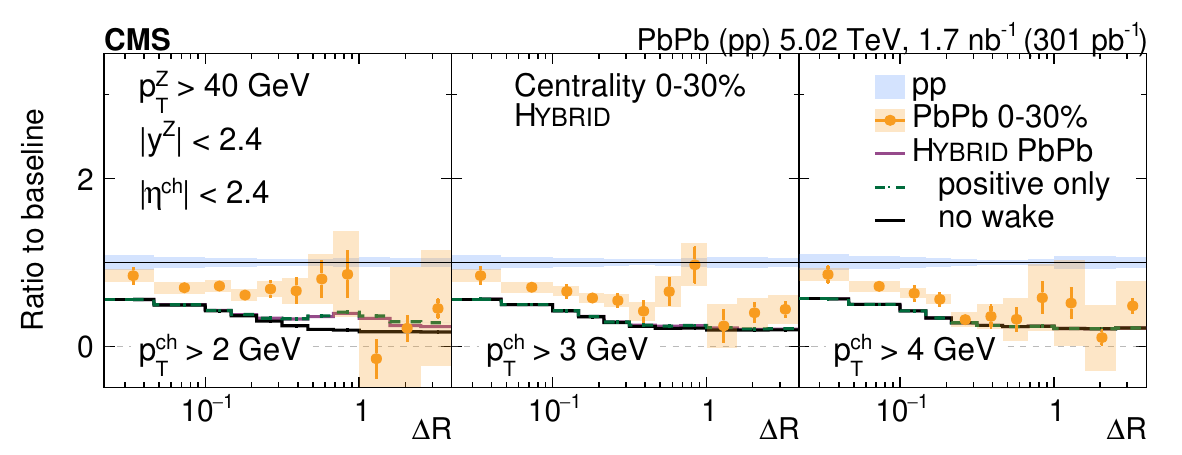}
    \includegraphics[width=\paperfigwidth]{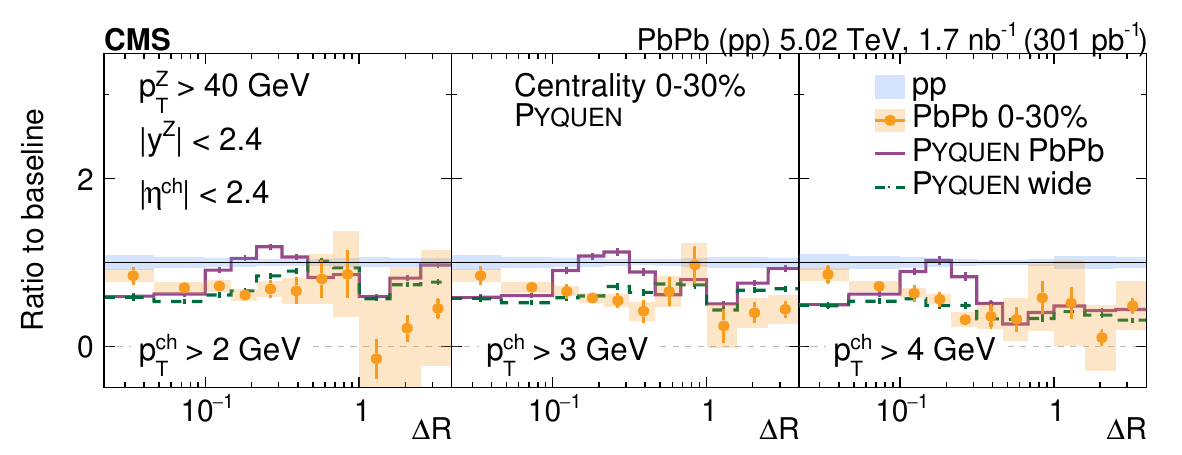}
    \caption{Comparison of results in the 0--30\% centrality interval with the \jewel model (upper row), \hybrid model (middle row), and \pyquen model (lower row). 
	The different columns correspond to results obtained with different \ptt selections on tracks. 
    Markers show the ratios of the \PbPb measurements to the central value of the \pp measurement, with the uncertainties for the latter shown separately as the blue shaded areas.
    Lines correspond to different settings of the three models and the ratios are formed with respect to the vacuum baseline of the respective model.
    Partial contributions are also shown separately for the \jewel and \hybrid models, as described in the text. 
	The statistical uncertainties are shown as error bars, while the total systematic uncertainties are shown as shaded areas.
	}

    \label{fig:TheoryComparisonLog}
\end{figure*}

To gain deeper insights into the results, the 0--30\% \PbPb \EEC results, where the discrepancy between \PbPb and \pp data is strongest, 
are also compared to jet quenching models.
The ``Jet Evolution With Energy Loss'' (\jewel 2.2.0) model~\cite{Zapp:2008gi,Zapp:2012ak,Zapp:2013vla}, 
shown in the upper panels of Fig.~\ref{fig:TheoryComparisonLog}, 
simulates jet interactions with the QGP using pQCD-based methods. 
This model accounts for both radiative and collisional energy losses and predicts medium-induced modifications to jets, 
including the recoil of particles within the medium.
The model can be run in two modes: with recoil, conserving energy and momentum, and without recoil, 
which does not conserve energy and momentum and only retains the quenched parton shower without the recoiled medium constituents.
The recoil effects include both positive and negative contributions, 
and the extent of the positive portion of the recoil effects is also shown for reference.
The effect of recoil is most prominent at low \pt as seen in the higher-$\Delta R$ regime.  
The recoil effect diminishes when moving to higher \pt values where parton energy loss effects dominate.

The ``Hybrid model'' (\hybrid)~\cite{Casalderrey-Solana:2014bpa} utilizes the AdS/CFT correspondence to combine pQCD calculations 
with strong coupling dynamics for the simulation of jet interactions in a quark-gluon plasma. 
This model provides a framework for examining the energy loss and modifications of jets as they move in the QGP.
As shown in the middle panels of Fig.~\ref{fig:TheoryComparisonLog}, it overpredicts the amount of suppression at lower $\Delta R$.
Only a mild dependence is predicted for the medium effect, as shown by the curve labeled ``positive only," 
where only positive contributions from the wake are included, and by the one labeled ``no wake," where the wake effects are ignored altogether.

Finally, the ``Pythia Quenched" (\pyquen 1.5.3) model~\cite{Lokhtin:2011qq}, 
shown in the lower panels of Fig.~\ref{fig:TheoryComparisonLog}, 
approximates radiative and collisional energy loss mechanisms phenomenologically, without strictly enforcing local energy-momentum conservation.
The model can be used to predict the shower of high-energy partons traversing the QGP, 
resulting in medium-induced modifications to jet structures and particle correlations.
The model can be run with and without wide-angle radiation. 
At large angles, a similar \EEC is predicted in the two modes, 
while for intermediate angles a lower \EEC is predicted for the mode with wide-angle radiation.

In summary, the first measurement of an energy-energy correlator (\EEC) based on charged particles 
in \PZ boson tagged events in high-energy heavy ion collisions has been presented. 
The \EEC is determined by summing the products of transverse momenta for all particle pairs, excluding the \PZ boson decay products.
The results are based on lead-lead (\PbPb) collision data collected with the CMS detector at a nucleon-nucleon center-of-mass energy of 5.02\TeV.
Reference proton-proton (\pp) collision data at the same center-of-mass energy are also analyzed.  
The \EEC, which is expected to be sensitive to modifications of in-medium parton showers and to medium recoils, 
is measured for three different ranges of event centrality and for two particle transverse momentum (\ptt) thresholds.
Significant differences in \EEC values are observed between central \PbPb collisions and the \pp reference data, 
while the effect is diminished in more peripheral \PbPb events.
For particles with $\ptt > 4\GeV$, the \EEC values in central \PbPb collisions are smaller than those for the \pp reference data, consistent with significant parton energy loss. 
Lowering the threshold to $\ptt > 2\GeV$ reduces the relative suppression, consistent with a contribution from low-\pt particles produced by the medium response.
By comparing the results with different \ptt thresholds, the angular scale of the medium response can be mapped out, 
revealing that medium effects extend to large $\Delta R$ values.

\begin{acknowledgments}
We congratulate our colleagues in the CERN accelerator departments for the excellent performance of the LHC and thank the technical and administrative staffs at CERN and at other CMS institutes for their contributions to the success of the CMS effort. In addition, we gratefully acknowledge the computing centers and personnel of the Worldwide LHC Computing Grid and other centers for delivering so effectively the computing infrastructure essential to our analyses. Finally, we acknowledge the enduring support for the construction and operation of the LHC, the CMS detector, and the supporting computing infrastructure provided by the following funding agencies: SC (Armenia), BMFWF and FWF (Austria); FNRS and FWO (Belgium); CNPq, CAPES, FAPERJ, FAPERGS, and FAPESP (Brazil); MES and BNSF (Bulgaria); CERN; CAS, MoST, and NSFC (China); MINCIENCIAS (Colombia); MSES and CSF (Croatia); RIF (Cyprus); SENESCYT (Ecuador); ERC PRG and PSG, TARISTU24-TK10 and MoER TK202 (Estonia); Academy of Finland, MEC, and HIP (Finland); CEA and CNRS/IN2P3 (France); SRNSF (Georgia); BMFTR, DFG, and HGF (Germany); GSRI (Greece); MATE and NKFIH (Hungary); DAE and DST (India); IPM (Iran); SFI (Ireland); INFN (Italy); MSIT and NRF (Republic of Korea); MES (Latvia); LMTLT (Lithuania); MOE and UM (Malaysia); BUAP, CINVESTAV, CONACYT, LNS, SEP, and UASLP-FAI (Mexico); MOS (Montenegro); MBIE (New Zealand); PAEC (Pakistan); MSHE, NSC, and NAWA (Poland); FCT (Portugal);  MESTD (Serbia); MICIU/AEI and PCTI (Spain); MOSTR (Sri Lanka); Swiss Funding Agencies (Switzerland); NSTC (Taiwan); MHESI (Thailand); TUBITAK and TENMAK (T\"{u}rkiye); NASU (Ukraine); STFC (United Kingdom); DOE and NSF (USA).
\end{acknowledgments}\section*{Data availability} Release and preservation of data used by the CMS Collaboration as the basis for publications is guided by the  \href{https://doi.org/10.7483/OPENDATA.CMS.1BNU.8V1W}{CMS data preservation, re-use and open access policy}.

\bibliography{auto_generated}

\cleardoublepage \appendix\section{The CMS Collaboration \label{app:collab}}\begin{sloppypar}\hyphenpenalty=5000\widowpenalty=500\clubpenalty=5000\cmsinstitute{Yerevan Physics Institute, Yerevan, Armenia}
{\tolerance=6000
A.~Belyaev\cmsorcid{0000-0003-1692-1173}, A.~Gevorgyan\cmsorcid{0000-0003-2751-9489}, A.~Hayrapetyan, A.~Tumasyan\cmsAuthorMark{1}\cmsorcid{0009-0000-0684-6742}
\par}
\cmsinstitute{Institut f\"{u}r Hochenergiephysik, Vienna, Austria}
{\tolerance=6000
P.S.~Hussain\cmsorcid{0000-0002-4825-5278}, M.~Sonawane\cmsorcid{0000-0003-0510-7010}
\par}
\cmsinstitute{Marietta Blau Institute for Particle Physics, Vienna, Austria}
{\tolerance=6000
W.~Adam\cmsorcid{0000-0001-9099-4341}, L.~Benato\cmsorcid{0000-0001-5135-7489}, T.~Bergauer\cmsorcid{0000-0002-5786-0293}, M.~Dragicevic\cmsorcid{0000-0003-1967-6783}, S.~Gundacker\cmsorcid{0000-0003-2087-3266}, A.K.~Guven\cmsorcid{0009-0004-5670-5138}, M.~Jeitler\cmsAuthorMark{2}\cmsorcid{0000-0002-5141-9560}, N.~Krammer\cmsorcid{0000-0002-0548-0985}, A.~Li\cmsorcid{0000-0002-4547-116X}, D.~Liko\cmsorcid{0000-0002-3380-473X}, M.~Matthewman, A.~Pfeiffer\cmsorcid{0000-0001-5328-448X}, J.~Schieck\cmsAuthorMark{2}\cmsorcid{0000-0002-1058-8093}, R.~Sch\"{o}fbeck\cmsAuthorMark{2}\cmsorcid{0000-0002-2332-8784}, M.~Shooshtari\cmsorcid{0009-0004-8882-4887}, N.~Van~Den~Bossche\cmsorcid{0000-0003-2973-4991}, W.~Waltenberger\cmsorcid{0000-0002-6215-7228}, C.E.~Wulz\cmsAuthorMark{2}\cmsorcid{0000-0001-9226-5812}
% ...
\par}
$^{1}$Also at Yerevan State University, Yerevan, Armenia\\
$^{2}$Also at Technische Universit\"{a}t Wien, Vienna, Austria\\
% ...
\end{sloppypar}
\end{document}